\documentclass[letterpaper,10pt]{article}

\PassOptionsToPackage{lang=all}{jabbrv}

\usepackage{opticameet3}
\usepackage{amsmath}
\usepackage{graphicx}
\usepackage{microtype}
\usepackage[colorlinks=true,bookmarks=false,citecolor=blue,urlcolor=blue]{hyperref}

\usepackage{multicol}

\newcommand\authormark[1]{\textsuperscript{#1}}

\graphicspath{{./}{v2/}}

\begin{document}

\title{Physics-Informed QoT Model\\Under Variable Spectral Loading\vspace{-6mm}}
\author{
Peyman Pahlevanzadeh\authormark{*},
Giacomo Borraccini, Agastya Raj,  Marco Ruffini
}
\address{
School of Computer Science and Statistics, IRIS research group, Trinity College Dublin, Ireland

}

\email{\authormark{*}pahlevap@tcd.ie
\vspace{-7mm}}

\begin{abstract}
We propose a physics-informed hybrid QoT model for variable spectral loading. On two laboratory topologies, its median SNR error at unseen loadings is 0.05--0.07~dB, enabling margin reduction without compromising reliability.
\copyright~2027 The Author(s)
\end{abstract}

\begin{figure}[b!]
    \centering
    \includegraphics[width=0.89\linewidth]{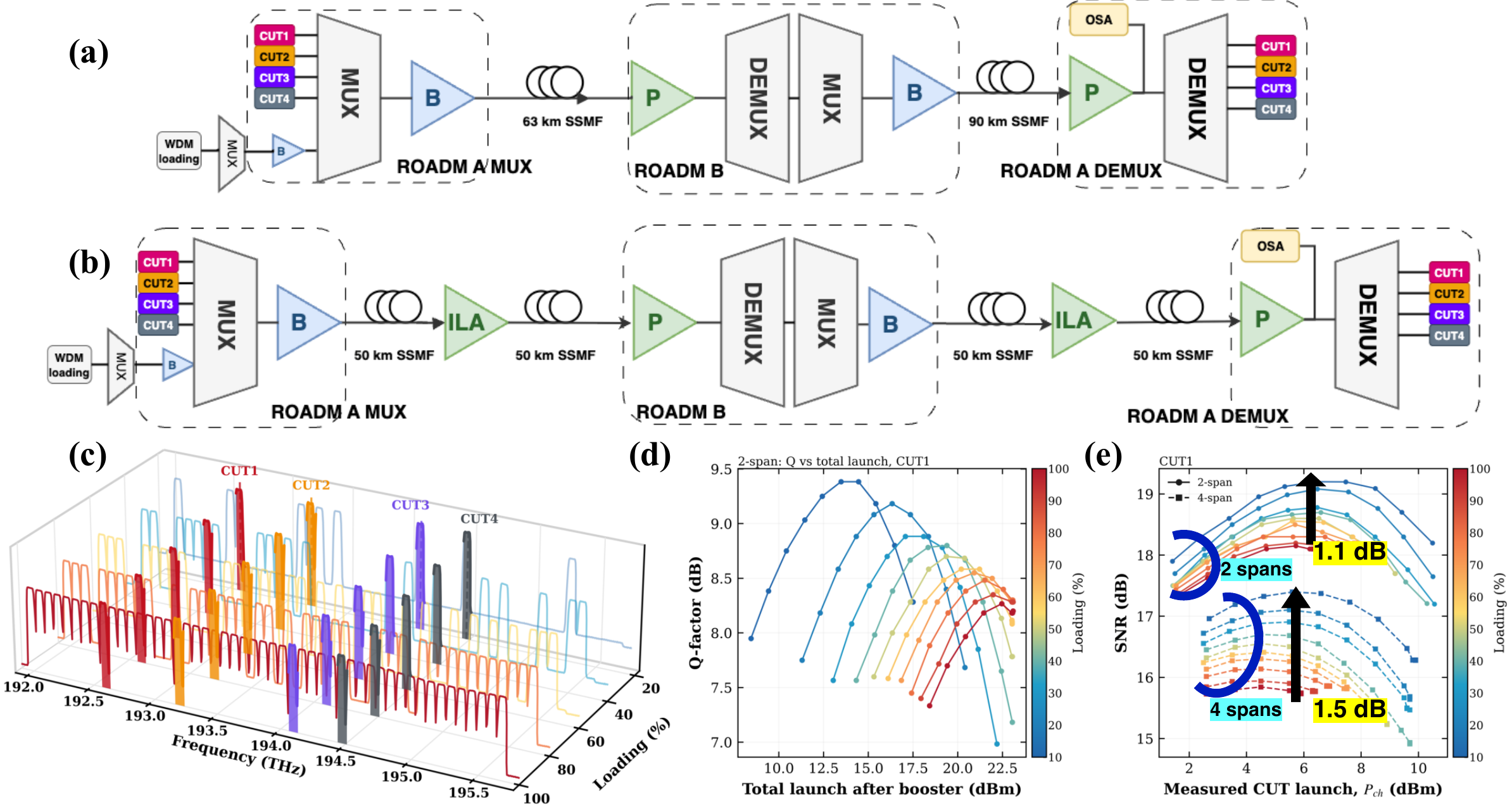}
    \vspace{-4mm}
    \caption{Experimental setup and measured loading behaviour.
    (a)~Two-span line. (b)~Four-span line. (c)~Measured spectra at five of the
    ten loadings. (d)~Q-factor versus total launch, two-span, CUT1. (e)~SNR versus
    per-channel launch, both lines.}
    \label{fig:loading}
\end{figure}

\vspace{-2mm}
\section{Introduction}
\vspace{-2mm}
Optical networks are run with margins that keep every channel error-free over the life of a line, while channels are added and dropped as traffic changes \cite{pointurier17}. Line systems handle this changing load with one of two spectral loading strategies.
One strategy is to enforce full load from day one by filling the unoccupied spectrum with amplified spontaneous emission (ASE), in which case performance is stable and the margin is set once \cite{filer19}.
However, every line then runs at its worst case from day one, and the higher quality of transmission (QoT) of a partly loaded line is never exploited.
The other strategy is to use variable loading.
In this case the margin reserved for full load can be reduced while the line is partly loaded, but the QoT shifts with every channel added or dropped, so this needs a QoT model that stays accurate in such a dynamic environment. 
The effect of this shift on the OSNR has been investigated experimentally in \cite{borraccini25ecoc}. Several QoT models have been proposed in the literature, and they can be grouped into physics-based, data-driven and hybrid approaches \cite{pointurier21}.
Analytical models of nonlinear interference, most notably the Gaussian-noise (GN) model and its extensions, accept an arbitrary launched spectrum \cite{poggiolini13}, but they assume knowledge of physical parameters that are typically unknown, or only nominally known, in a brownfield link \cite{pointurier21}.
Learned QoT models avoid this dependence and fall into two families \cite{wang25}.
The first, end-to-end learning, treats the line system as a single black box and needs a large training set for every new link.
The second, a cascade of learned or refined component models (e.g., EDFAs and fibre spans), handles dynamic loading but requires a model for each amplifier and span \cite{wang25,morette22,karunakaran26}.
More recently, physics-informed hybrids \cite{daros26} combine the two approaches: they train a learned correction on the residual of an analytical baseline and reach a given accuracy with fewer measurements than a purely data-driven model \cite{mansour24,nevin21}, but they have so far used a static spectrum.
None of these models predicts the SNR of a line under variable loading from in-service data alone: analytical models need parameters the line does not expose, learned models need either a large dataset per link or a characterised model per device, and hybrids have yet to be tested on a changing spectrum.

In this paper, we close this gap by proposing a hybrid model for metro lines under variable spectral loading: a physics-based backbone with a single learned correction on the residual of the whole link, trained only on data that the line already reports. We demonstrate it on two metro lines with loading from 10\% to 100\%, at loadings never seen in training and on a second line, and compare it with a physics-based and a data-driven model.

\vspace{-2mm}
\section{Experimental Setup for Data Collection}
\vspace{-2mm}
Figs.~\ref{fig:loading}(a) and (b) show the two transmission lines used to develop and test the models. Both are built on the OpenIreland testbed from Lumentum ROADMs and ADVA TeraFlex transceivers. The two-span line (63 and 90~km) carries four channels under test (CUTs) as DP-32QAM at 50~GBd, and the four-span line (four 50~km spans with two in-line amplifiers) carries them as DP-16QAM at 63~GBd.
Both lines use a 75~GHz grid and ten channel loadings from 10\% to 100\%. 
For each loading the occupied channels were chosen at random, and the same channel indices were used on both lines; Fig.~\ref{fig:loading}(c) shows the measured spectra at five of the ten loadings. The booster gain was then swept in 1~dB steps at every loading. On the two-span line only the transmit-side booster was changed, from 8 to 17~dB, giving 100 states. 
On the four-span line both boosters were swept, ROADM A from 7 to 18~dB and ROADM B from 7 to 12~dB, giving 720 states. A \emph{state} is one loading and gain setting with its four CUTs, and it is never split between training and test. Each state records the ROADM power telemetry and the SNR derived from the measured BER.
\begin{figure}[b!]
    \centering
    \includegraphics[width=0.84 \linewidth]{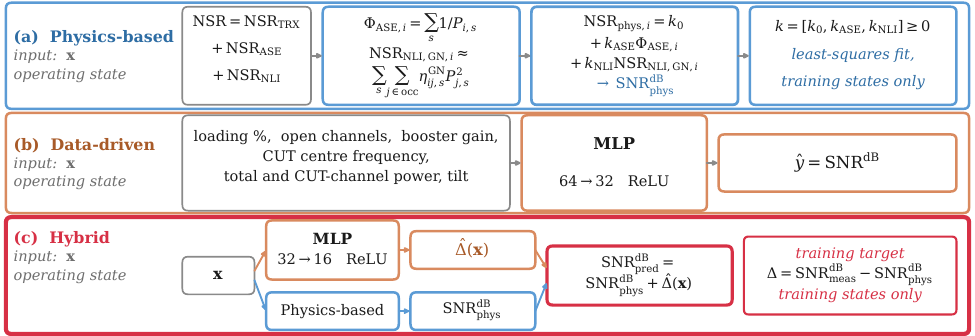}
    \vspace{-2mm}
    \caption{The three models. (a)~Physics-based, three non-negative
    coefficients fitted on training states only. (b)~Data-driven, operating
    state to SNR. (c)~Hybrid, the physics-based prediction plus a learned correction.}
    \vspace{-2mm}
    \label{fig:models}
\end{figure}
These measurements show what variable loading offers. Fig.~\ref{fig:loading}(d) shows how the optimum moves with loading: as channels are added the total launch power at the optimum rises while the optimum per-channel power falls, so no single launch-power target serves every loading. 
Fig.~\ref{fig:loading}(e) shows that, at its optimum launch power, the SNR of CUT1 is 1.1~dB higher at 10\% loading than at full load on the two-span line, and 1.5~dB higher on the four-span line. A line filled with ASE is planned for full load from day one; under variable loading its margin can be reduced by this amount while the load is low, if the QoT model tracks the loading.

\vspace{-2mm}
\section{Proposed Hybrid Model}
\vspace{-2mm}
Fig.~\ref{fig:models} shows the three models that we compare. All predict the SNR of a CUT from the telemetry of the line. The \emph{physics-based} model, Fig.~\ref{fig:models}(a), follows the noise decomposition of \cite{mansour24}: the noise-to-signal ratio (NSR) is the sum of a transceiver term, an ASE term and a nonlinear term. The last two are computed from the launch spectrum of every span, the nonlinear one with the GN model \cite{poggiolini13}, so the model takes the loading into account. Three non-negative coefficients weight the terms and are fitted by least squares on the training states only. The \emph{data-driven} model, Fig.~\ref{fig:models}(b), maps the operating state of the line, listed in the panel, directly to the SNR with a multilayer perceptron (MLP) of two hidden layers, 64 and 32 units with ReLU.
 The physics-based model follows the SNR as launch power and loading change, but its three terms leave an error that varies with the operating point and even changes sign between low and full loading. The data-driven model can learn this error, but it must also learn what the physics already knows, which takes many measurements. 
 
 The proposed \emph{hybrid} model, Fig.~\ref{fig:models}(c), is a combination of the previous two architectures: it keeps the physics-based prediction and adds to it a correction in dB from a second MLP, which sees the same operating state. This correction is trained on the residual between the measured and the physics-based SNR, so it learns only what the physics gets wrong. That residual is a simpler function of the state than the SNR itself, and the second MLP is accordingly half the width of the first, with 32 and 16 units. The physics therefore carries the hard part: it captures how the SNR responds to launch power and to the occupied channels, and leaves the correction small and smooth enough to be fitted from only a few training loadings.

\begin{figure}[t!]
    \centering
    \includegraphics[width=0.9\linewidth]{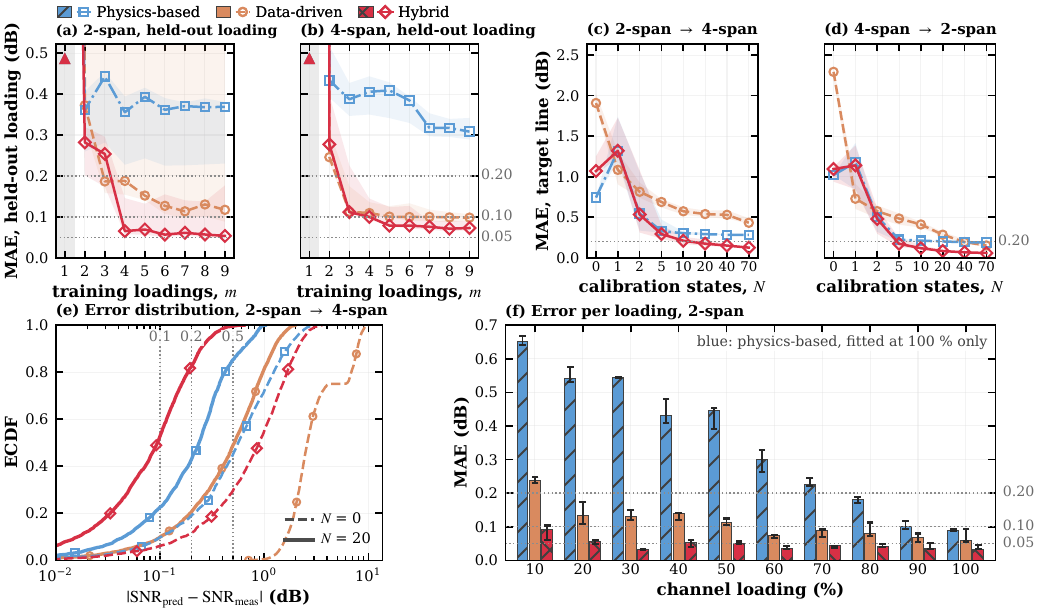}
    \vspace{-4mm}
    \caption{Model comparison on the two lines. (a),~(b)~MAE at a held-out
    loading against training loadings $m$; grey strip: $m=1$, off scale and
    excluded. (c),~(d)~MAE on the target line against calibration states $N$.
    (e)~Error distribution, two-span to four-span. (f)~MAE per loading,
    two-span. Bands and error bars: interquartile range.}
    \vspace{-5mm}
    \label{fig:results}
\end{figure}

\vspace{-2mm}
\section{Results}
\vspace{-2mm}
\textbf{Unseen loading.} To test loadings never seen in training, we hold out one loading (10, 50 or 100\%) and train the models on $m$ of the other nine. Figs.~\ref{fig:results}(a) and (b) show the mean absolute error (MAE) at the held-out loading, as its median over repeated random splits. The physics-based model gains little from more training loadings: it stays near 0.37~dB on the two-span line and falls only from 0.43 to 0.31~dB on the four-span line. Because its correction learns the loading-dependent error left by the physics, the hybrid model reaches about 0.07 and 0.10~dB on the two lines with four training loadings, and 0.05 and 0.07~dB with nine. This is four to seven times lower than the physics-based model, and small compared with the margin reduction of up to 1.1 to 1.5~dB that variable loading allows. The data-driven model learns more slowly and stays at about twice the hybrid error on the two-span line; on the four-span line, where seven times as many states are available for training, the two are close.

\textbf{Transfer learning.} Each model is trained on one line (the source) and transferred to the other (the target), first unchanged ($N=0$) and then after it is adapted on $N$ calibration states measured on the target line: the coefficients are refitted and the MLPs are trained further. Figs.~\ref{fig:results}(c) and (d) show the error on the remaining states of the target line. Without calibration no model is accurate: the physics-based model is the best at 0.74 to 1.02~dB, the hybrid is at about 1.1~dB and the data-driven model at about 2~dB, so the learned correction is specific to a line. A few calibration states are enough to recover it. One is not enough, because the coefficients cannot be refitted reliably on a single state, which explains the rise at $N=1$. From $N=5$ the hybrid is below the physics-based model, and with $N=20$ it reaches 0.17~dB on the four-span line and 0.08~dB on the two-span line, the lowest of the three. On the four-span line, these 20 states are less than 3\% of its 720. Fig.~\ref{fig:results}(e) shows the distribution of the error on the four-span line: with $N=20$, 82\% of the hybrid errors are below 0.2~dB, against 43\% for the physics-based model and 21\% for the data-driven model.

\textbf{Per loading.} Fig.~\ref{fig:results}(f) shows the error at each loading of the two-span line. Here the hybrid and data-driven models are trained on 70\% of the states of every loading, while the physics-based model (blue) is fitted at full load only, as for a line that is set up fully loaded. This model is accurate where it was fitted, at 0.09~dB, but its error grows as channels are removed and reaches 0.65~dB at 10\% loading. It under-predicts the SNR, and so would give up more than half of the 1.1~dB margin reduction available at 10\% loading. Fitted on all loadings, as in the other panels, it is still between 0.05 and 0.34~dB. The hybrid model stays between 0.03 and 0.09~dB at every loading, and the data-driven model is about twice as high.

\vspace{-2mm}
\section{Conclusion}
\vspace{-2mm}
In this work, we proposed a hybrid QoT model for metro lines under variable spectral loading, in which a neural network corrects a physics-based prediction using only data the line already reports. Experiments on two different topologies show a median test error of 0.05 to 0.07~dB at held-out loadings, four to seven times lower than the physics-based model alone, and 0.08 to 0.17~dB on a target line with 20 calibration states. This accuracy allows the margin of a partly loaded line to be reduced by up to 1.1 to 1.5~dB, rather than set for full load with ASE.

{\footnotesize
\fontdimen2\font=1pt
\noindent\textbf{Acknowledgments.} Supported by Research Ireland Grants 22/FFP-A/10598 (Twilight), 18/RI/5721 (OpenIreland) and 23/RC/13506 (RINN AI).
\vspace{-2mm}
\begin{multicols}{2}

\end{multicols}
 }

\begin{thebibliography}{10}
\vspace{-2mm}
\setlength{\itemsep}{0pt}
\setlength{\parskip}{0pt}

\bibitem{pointurier17} Y. Pointurier, JOCN, 9.1, A9--A17, 2017.

\bibitem{filer19}
M. Filer et al., JOCN, 11.10, C94--C108, 2019.

\bibitem{borraccini25ecoc}
G. Borraccini et al., ECOC, W.02.01.84, 2025.

\bibitem{pointurier21}
Y. Pointurier, JOCN, 13.4, B60--B71, 2021.

\bibitem{poggiolini13}
P. Poggiolini et al., JLT, 32.4, 694-721, 2014.

\bibitem{wang25}
Z. Wang et al., OFC, Tu3I.6, 2025.

\bibitem{morette22}
N. Morette et al., OFC, M3F.1, 2022.

\bibitem{karunakaran26}
V. Karunakaran et al., OFC, Tu2C.3, 2026.

\bibitem{daros26}
F. Da Ros et al., OFC, M3K.3, 2026.

\bibitem{mansour24}
M. Mansour et al., JLT, 42.17, 5928-5935, 2024.

\bibitem{nevin21}
J. W. Nevin et al., JLT, 39.21, 6833-6844, 2021.

\end{thebibliography}
\end{document}